\documentclass[letterpaper]{article}
\usepackage[preprint]{aaai2027}
\usepackage[hyphens]{url}
\usepackage{graphicx}
\usepackage{natbib}
\usepackage{caption}
\usepackage{amsmath,amssymb}
\usepackage{booktabs}
\usepackage{bm}
\newcommand{\best}[1]{\bm{#1}}
\title{Q-REM: Hybrid Quantum-Conditioned Physics-Aware Latent Diffusion for Continuous Radio Map Generation}
\author{%
    Zhaoyu Liu\textsuperscript{\rm 1,\rm 3}\equalcontrib,
    Fei Gu\textsuperscript{\rm 2}\equalcontrib,
    Yuan Yang\textsuperscript{\rm 1,\rm 3},
    Peide Li\textsuperscript{\rm 3},
    Xiangkai Wang\textsuperscript{\rm 1,\rm 3},
    YuLin Wei\textsuperscript{\rm 4},
    Liu Cao\textsuperscript{\rm 1,\rm 3}\corresponding
}
\affiliations{%
    \textsuperscript{\rm 1}City University of Hong Kong (Dongguan);
    \textsuperscript{\rm 2}Hong Kong Polytechnic University\\
    \textsuperscript{\rm 3}City University of Hong Kong;
    \textsuperscript{\rm 4}Nanjing University\\
    \{72515198, 72515475, 72501108, liu.cao\}@cityu-dg.edu.cn,\\
    feiii.gu@connect.polyu.hk, peideli2-c@my.cityu.edu.hk, weiyl@lamda.nju.edu.cn
}

\begin{document}
\maketitle

\begin{abstract}
Radio environment maps (REMs) provide spatial channel knowledge for
environment-aware wireless control. However, existing
coordinate-conditioned generators are often limited to fixed scenes,
operate in pixel space, and fail to separate distance-dependent
propagation from obstacle-induced effects. To address these limitations,
we propose Q-REM, a quantum-conditioned physics-aware latent diffusion
framework for continuous and multi-scene radio-map generation.
Q-REM integrates transmitter heatmaps, Fourier coordinate features,
and scene geometry with a compact parameterized quantum circuit
for multi-scale conditioning of a classical latent U-Net.
Each REM is decomposed into an analytical log-distance prior and a
learned residual, while physics-aware objectives regularize radial
propagation and local coordinate responses. Experiments on
RadioMapSeer and UrbanRadio3D demonstrate consistent improvements
under unseen-Tx-coordinate, spatial-block extrapolation, and
unseen-city protocols. Under unseen-city evaluation, the
PQC-conditioned model reduces RMSE by $42.7\%$ and $38.9\%$
over the parameter-matched classical counterpart, while Q-REM
further reduces RMSE relative to Q-LDM by $62.4\%$ and $59.8\%$
and achieves SSIM values of $0.96$ and $0.93$.
Component ablations and finite-shot evaluations further validate
propagation consistency and the robustness of quantum conditioning.
\end{abstract}

\section{Introduction}

A radio environment map (REM) characterizes received power or path loss over a spatial region, serving as a critical environmental representation for coverage analysis, network planning, transmitter deployment, and mobility control. Conventional REM construction relies on extensive measurements or repeated ray tracing, both of which become prohibitively costly when a controller must evaluate many candidate transmitter locations. Learning-based surrogates provide a more efficient alternative by directly predicting dense radio maps from transmitter and environmental information.

\textbf{The Spectral Bias and Generalization Bottleneck.} Continuous REM generation remains fundamentally challenging because the output is a high-dimensional, non-stationary spatial field, whereas the transmitter coordinate is a low-dimensional continuous condition. While nearby transmitter locations induce smooth, low-frequency changes in open regions, building corners, visibility transitions, and multipath propagation cause abrupt, high-frequency spatial variations. Existing coordinate-conditioned neural networks struggle to fit these high-frequency scattering effects due to the \textit{spectral bias} often observed in classical MLPs. Furthermore, a useful model must preserve precise transmitter locality, exploit scene geometry, and generalize beyond both the coordinates and urban layouts observed during training. Existing deterministic predictors provide fast map estimation but are usually optimized for a single-valued mapping under predefined scene configurations \cite{levie2021radiounet,lee2024scalable,11270936}. Recent diffusion-based methods improve generative flexibility \cite{wang2025radiodiff,zhao2025radiodiff3d}, while a coordinate-conditioned DDPM demonstrates continuous transmitter queries using a Gaussian heatmap \cite{cao2025ccddpm,11404404,11797056}. Nevertheless, the latter remains tied to a fixed scene, performs diffusion directly in the computationally expensive pixel space, and fails to explicitly distinguish the analytical propagation structure from obstacle-dependent residual effects.

\textbf{Addressing Spectral Bias via Hybrid Quantum Conditioning.} To address these fundamental limitations, we propose Q-REM, a hybrid quantum-conditioned physics-aware latent diffusion model designed for scalable, continuous, and multi-scene radio-map generation. Q-REM uses two complementary conditioning paths. A spatial path combines a transmitter heatmap with scene rasters to preserve exact locality and environmental structure, while a vector path encodes normalized coordinates, Fourier features, and a compact scene descriptor \cite{rodriguez2025neural,gu2026matthew,chen2026quantumdiffusion}. Crucially, we introduce a \textit{quantum--classical inductive bias}: a small parameterized quantum circuit (PQC) transforms the vector condition into a quantum latent representation that modulates a classical latent U-Net \cite{wang2025predictive,recio2025single}. The quantum component is deliberately restricted to global conditioning---it neither represents the radio map nor replaces the classical denoising process, circumventing scalability issues while using quantum transformations as an alternative conditioning representation.

\textbf{Analytical-Residual Decomposition.} To ensure physical consistency and simplify the generative landscape, Q-REM further decomposes the target map into an analytical log-distance prior and a learned residual \cite{zhang2025quantumimplicit,bermejo2026quantum,hur2025generalization}. By decoupling these components, the diffusion model focuses exclusively on fitting the complex, non-stationary obstacle- and multipath-dependent effects. Meanwhile, soft physical objectives regularize the decoded clean maps to enforce radial propagation consistency, avoiding the imposition of unrealistic pixelwise monotonicity on the predicted noise.

Our main contributions are summarized as follows:
\begin{itemize}
    \item We formulate continuous multi-scene REM generation as a scene-aware conditional latent diffusion problem, combining transmitter-local spatial conditioning with Fourier coordinate and scene representations.

    \item We introduce a compact PQC conditioner to provide a \textit{quantum inductive bias} for multi-scale modulation of a classical latent U-Net, and construct a parameter-matched classical conditioner with identical inputs, outputs, and injection sites for a controlled comparison.

    \item We develop a \textit{physics-residual decomposition} that separates analytical distance-dependent propagation from learned obstacle- and multipath-dependent residuals, regularizing radial consistency and local coordinate continuity directly on the decoded radio maps.

    \item Experiments on RadioMapSeer and UrbanRadio3D demonstrate consistent improvements under unseen-coordinate, spatial-block, and the highly challenging unseen-city protocols. Q-REM also improves radial-profile accuracy, propagation-trend agreement, low-data generalization, and finite-shot robustness.
\end{itemize}

\section{Related Work}

\textbf{Learning-based and generative radio maps.} Radio-map estimation has evolved from empirical propagation
models and computationally intensive ray tracing to
data-driven dense spatial prediction
\cite{feng2025survey,11151706}. RadioUNet introduced a convolutional
encoder--decoder for predicting path-loss maps from urban
geometry and transmitter locations
\cite{levie2021radiounet,11563497}. RadioMapSeer and
RadioMap3DSeer subsequently enabled large-scale evaluation
over realistic city layouts and three-dimensional building
geometry \cite{yapar2022dataset,yapar2024challenge}.
PMNet further investigated scalable and cross-scenario
path-loss prediction through supervised learning and transfer
learning \cite{wei2025optimizing,lee2024scalable}. These
deterministic methods provide strong baselines, but generally
learn a single-valued mapping for a predefined transmitter
and scene configuration.

Recent studies formulate radio-map construction as a
conditional generative problem. RM-Gen employs conditional diffusion for radio-map
generation from limited observations \cite{luo2025rmgen},
while RadioTrace integrates transmitter-coordinate
estimation into reverse diffusion \cite{yang2026radiotrace}. RadioDiff employs a
denoising diffusion model for sampling-free dynamic radio-map
construction \cite{wang2025radiodiff}, while 3D-RadioDiff
introduces altitude conditioning for aerial radio maps
\cite{zhao2025radiodiff3d}. WiFi-Diffusion combines sparse
measurements, environmental priors, and candidate selection
for ultra-low-sampling-rate reconstruction
\cite{liu2025wifidiffusion}. Physics-informed variants such as RadioDiff-$k^2$
incorporate electromagnetic constraints to capture
multipath propagation effects.
\cite{11812589,wang2026radiodiffk2,liu2026phylayermodelingthroughputdrivenadaptation}. A lightweight
coordinate-conditioned DDPM further demonstrates continuous
transmitter-coordinate queries within a fixed scene
\cite{cao2025ccddpm,cao2026hierarchical}. In contrast, Q-REM jointly addresses
continuous coordinates, multi-scene generalization, compact
quantum conditioning, and propagation-consistent latent
generation.

\textbf{Conditional latent diffusion.} DDPMs learn a reverse process from a fixed Gaussian
corruption process \cite{ho2020ddpm,liu2026agenticlinkdreameradaptiveneurofuzzy}, while DDIM enables
deterministic sampling with fewer reverse steps
\cite{song2021ddim}. Latent diffusion reduces spatial cost by
performing denoising in an autoencoded representation
\cite{rombach2022ldm}, and FiLM provides an effective
mechanism for injecting global conditions into intermediate
network features \cite{perez2018film,liang2026mosu2longrangenavigationmultimodal}. Scientific-field generation has also benefited from compact latent representations, coordinate-aware conditioning, and physics-informed function-space modeling
\cite{du2024confield,quinn2026conditioning}. Radio maps, however, differ from
natural images because their values have physical units and
contain a dominant distance-dependent propagation component.
Q-REM therefore models the residual of an analytical
log-distance prior and evaluates physical constraints on the
decoded clean-map estimate rather than on predicted noise.

\textbf{Hybrid quantum generative learning.}
Parameterized quantum circuits provide trainable nonlinear
feature maps for hybrid quantum--classical models
\cite{schuld2019feature,bergholm2018pennylane}. Data
re-uploading increases the expressiveness of compact circuits
\cite{perezsalinas2020reuploading}, although excessive depth
can lead to barren plateaus \cite{mcclean2018barren,oh2026multichannel}.
Recent studies have extended quantum circuits to diffusion
and generative modeling, including quantum diffusion models
\cite{cacioppo2023quantumdiffusion}, quantum denoising
architectures \cite{kolle2024qddm,11246696}, expectation-value-based
continuous generators \cite{barthe2025pqcgenerative}, and
hybrid quantum--classical latent diffusion
\cite{yeteraydeniz2025hybridldm}. Unlike approaches that
replace the denoiser or directly generate quantum or image
states, Q-REM uses a small PQC only as a scene--coordinate
conditioner for a classical latent U-Net. A
parameter-matched classical conditioner, finite-shot
evaluation, and quantum-noise analysis are used to isolate
the contribution and practical limitations of this hybrid
conditioning mechanism.

    \begin{figure*}[t]
        \centering
        \includegraphics[width=0.95\linewidth]{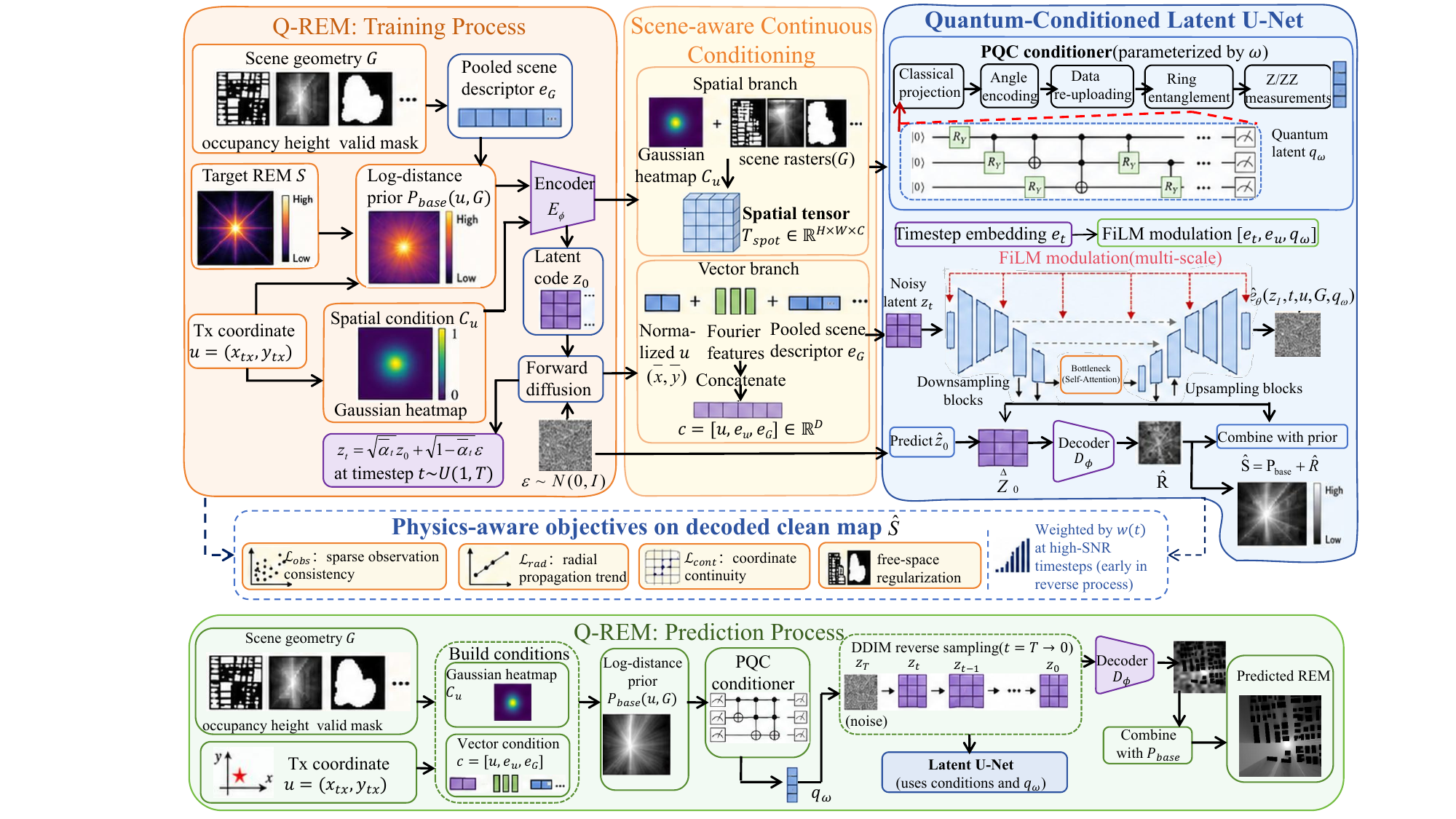}
        \caption{
Overview of Q-REM. The target REM is decomposed into an
analytical prior and a learned residual. Spatial and PQC-based conditions modulate the latent U-Net, while physics-aware objectives are applied to decoded clean-map estimates.
} 
            \label{fig:P_map}
    \end{figure*}

\section{Method}
\label{sec:method}

Q-REM decomposes a radio environment map (REM) into an
analytical distance-dependent prior and a learned
environment-dependent residual. The residual is modeled in a
compact latent space by a classical diffusion U-Net. Exact
transmitter locality and scene geometry are supplied through a
spatial conditioning branch, while normalized coordinates,
Fourier features, and a global scene descriptor are processed by a
compact parameterized quantum circuit (PQC) for multi-scale
feature modulation. Physics-aware objectives are evaluated on the
decoded clean-map estimate \cite{bastek2025physics}.

\subsection{Task Formulation}
\label{subsec:task_formulation}

Let a sample be denoted by $(S,\bm{u},G)$, where
$S\in\mathbb{R}^{H\times W}$ is a received-power or path-loss
REM in physical units,
$\bm{u}=(x_{\mathrm{tx}},y_{\mathrm{tx}})$ is the recorded
transmitter (Tx) coordinate, and $G$ contains the available scene
rasters, such as building occupancy, building height, validity,
and optional line-of-sight (LoS) masks. We learn
$p_{\theta}(S\mid \bm{u},G)$, which supports generation at arbitrary Tx coordinates in both
seen and unseen urban scenes.
Since received power and path loss have opposite physical
directions, we define a unified reception-strength map
\begin{equation}
Y=s_{\mathcal D}S,\qquad
s_{\mathcal D}=
\begin{cases}
+1, & \text{received power},\\
-1, & \text{path loss},
\end{cases}
\label{eq:semantic_sign}
\end{equation}
such that a larger value of $Y$ always denotes stronger
reception. All propagation-related objectives are formulated in
the unified $Y$ domain.

\subsection{Physics-Residual Latent Diffusion}
\label{subsec:residual_diffusion}

\subsubsection{Analytical Propagation Prior}

Let $d(\mathbf{p},\mathbf{u})$ denote the physical distance between receiver location $\mathbf{p}$ and the queried Tx coordinate $\mathbf{u}$. We construct a log-distance prior
\begin{equation}
Y_{\mathrm{base}}(p;\bm{u})
=
a_{\mathcal D}
-
10n_{\mathcal D}
\log_{10}
\left(
\frac{d(p,\bm{u})+d_0}{d_0}
\right),
\label{eq:base_prior}
\end{equation}
where $d_0$ is a reference distance, $a_{\mathcal D}$ is the reference reception strength, and $n_{\mathcal D}$ is the path-loss exponent. When simulator parameters are unavailable, $a_{\mathcal D}$ and $n_{\mathcal D}$ are fitted using the training split only. The target residual is
\begin{equation}
R=Y-Y_{\mathrm{base}}.
\label{eq:residual}
\end{equation}
This decomposition removes the dominant distance-dependent trend
and allows the generative model to focus on shadowing,
diffraction, visibility transitions, and multipath effects.

\subsubsection{Residual Latent Diffusion}

A compact autoencoder $E_{\phi},D_{\phi}$ maps the residual to a
latent representation:
\begin{equation}
z_0=E_{\phi}(R),
\qquad
\widehat R=D_{\phi}(z_0).
\label{eq:autoencoder}
\end{equation}
It is pretrained using reconstruction, gradient, and SSIM losses
on valid receiver pixels and is subsequently frozen.

For diffusion timestep $t$ and Gaussian noise
$\epsilon\sim\mathcal N(0,I)$, the forward process is
\begin{equation}
z_t
=
\sqrt{\bar{\alpha}_t}z_0
+
\sqrt{1-\bar{\alpha}_t}\epsilon,
\label{eq:forward_diffusion}
\end{equation}
where $\bar{\alpha}_t$ is determined by the noise schedule.
The latent U-Net predicts
\begin{equation}
\widehat{\epsilon}_{\theta}
=
\epsilon_{\theta}
\left(
z_t,t,C_{\bm{u}},G,q_{\omega}
\right),
\label{eq:noise_prediction}
\end{equation}
where $C_{\bm{u}}$ is the spatial Tx condition and $q_{\omega}$
is the PQC-derived conditioning latent. The basic diffusion
objective is
\begin{equation}
\mathcal L_{\mathrm{diff}}
=
\mathbb E_{z_0,t,\epsilon}
\left[
\left\|
\epsilon-\widehat{\epsilon}_{\theta}
\right\|_2^2
\right].
\label{eq:diffusion_loss}
\end{equation}

To evaluate physical objectives, we recover the predicted clean
latent and decoded map:
\begin{equation}
\widehat z_0
=
\frac{
z_t-\sqrt{1-\bar{\alpha}_t}\widehat{\epsilon}_{\theta}
}{
\sqrt{\bar{\alpha}_t}
},
\qquad
\widehat Y
=
Y_{\mathrm{base}}+D_{\phi}(\widehat z_0).
\label{eq:clean_map}
\end{equation}
The REM in its original convention is
$\widehat S=s_{\mathcal D}\widehat Y$.

\subsection{Scene-Aware Continuous Conditioning}
\label{subsec:continuous_conditioning}

Q-REM uses complementary spatial and vector conditions. The
spatial branch preserves exact Tx locality and scene geometry,
whereas the vector branch provides compact global modulation.

\subsubsection{Spatial Conditioning}

The Tx coordinate is represented by a Gaussian heatmap
\begin{equation}
C_{\bm{u}}(p)
=
\exp
\left(
-\frac{\|p-\bm{u}\|_2^2}{2\sigma_c^2}
\right),
\label{eq:tx_heatmap}
\end{equation}
where $\sigma_c$ controls the spatial spread. Its
latent-resolution version is concatenated with encoded scene
rasters and injected into the input and downsampling blocks of
the latent U-Net.

\subsubsection{Vector Conditioning}

The Tx coordinate is normalized to
\begin{equation}
\widetilde{\bm{u}}
=
\left[
\frac{2x_{\mathrm{tx}}}{W-1}-1,\,
\frac{2y_{\mathrm{tx}}}{H-1}-1
\right],
\end{equation}
and expanded using Fourier features:
\begin{equation}
e_{\bm{u}}
=
\left[
\sin(2^k\pi\widetilde{\bm{u}}),
\cos(2^k\pi\widetilde{\bm{u}})
\right]_{k=0}^{K_f-1}.
\label{eq:fourier_features}
\end{equation}
A global scene descriptor
$e_G=\operatorname{GAP}(E_G(G))$ is obtained from the encoded
scene features. The complete vector condition is
\begin{equation}
c=
\operatorname{Concat}
\left[
\widetilde{\bm{u}},e_{\bm{u}},e_G
\right].
\label{eq:vector_condition}
\end{equation}
Separating the spatial and vector branches preserves pixel-level
locality while allowing global scene-coordinate interactions.

\subsection{PQC-Based Quantum Conditioning}
\label{subsec:quantum_conditioning}

A classical projection maps $c$ to bounded encoding angles
\begin{equation}
\bm{\xi}
=
\pi\tanh
\left(
W_{\mathrm{in}}c+b_{\mathrm{in}}
\right).
\label{eq:angle_projection}
\end{equation}
For $n$ qubits and $L$ data-reuploading layers, the quantum state
is
\begin{equation}
|\psi(c)\rangle
=
\left[
\prod_{\ell=1}^{L}
U_{\mathrm{ent}}
U_{\mathrm{rot}}(\bm{\omega}_{\ell})
U_{\mathrm{enc}}(\bm{\xi})
\right]
|0\rangle^{\otimes n},
\label{eq:pqc}
\end{equation}
where $U_{\mathrm{enc}}$ uses angle encoding,
$U_{\mathrm{rot}}$ contains trainable Euler rotations, and
$U_{\mathrm{ent}}$ is a ring of controlled-NOT gates.

We measure single-qubit and neighboring two-qubit observables and
project them into the conditioning space:
\begin{equation}
q_{\omega}
=
W_{\mathrm{out}}
\left[
\langle Z_i\rangle,
\langle Z_iZ_{i+1}\rangle
\right]_{i=1}^{n}
+
b_{\mathrm{out}},
\label{eq:quantum_latent}
\end{equation}
where the qubit index is cyclic. At U-Net scale $\ell$, the
timestep embedding $e_t$, coordinate embedding $e_{\bm{u}}$, and
quantum latent $q_{\omega}$ generate FiLM parameters:
\begin{equation}
[\gamma_{\ell},\beta_{\ell}]
=
f_{\ell}
\left(
[e_t,e_{\bm{u}},q_{\omega}]
\right),
\widetilde h_{\ell}
=
(1+\gamma_{\ell})
\odot
\operatorname{Norm}(h_{\ell})
+
\beta_{\ell}.
\label{eq:film}
\end{equation}
The modulation is applied to multiple downsampling, bottleneck,
and upsampling blocks.

For a controlled comparison, the classical conditioner receives
the same input $c$, produces the same latent dimension, and
modulates exactly the same U-Net blocks. The complete classical
and quantum conditioning branches, including the input and output
projections, are matched in parameter count within $5\%$ \cite{coyle2025density,wang2026fundiff}.

\begin{table*}[tb]
\centering

\small
\setlength{\tabcolsep}{3.6pt}
\renewcommand{\arraystretch}{1.10}

\begin{tabular*}{\textwidth}{
@{\extracolsep{\fill}}
l
c
c
c
c
c
c
@{}
}
\toprule
&
\multicolumn{1}{c}{Unseen-Tx}
&
\multicolumn{1}{c}{Spatial-block}
&
\multicolumn{4}{c}{Unseen City}
\\
\cmidrule(lr){2-2}
\cmidrule(lr){3-3}
\cmidrule(lr){4-7}

Method
&
RMSE $\downarrow$
&
RMSE $\downarrow$
&
RMSE $\downarrow$
&
SSIM $\uparrow$
&
Radial MAE $\downarrow$
&
Trend viol. $\downarrow$
\\
\midrule

\multicolumn{7}{l}{\textbf{(a) RadioMapSeer}} \\
\midrule

Log-distance
& $5.92 \pm 0.08$
& $6.89 \pm 0.11$
& $9.72 \pm 0.18$
& $0.54 \pm 0.03$
& $4.86 \pm 0.13$
& $0.53 \pm 0.02$
\\

RadioUNet
& $4.21 \pm 0.12$
& $5.01 \pm 0.15$
& $8.74 \pm 0.21$
& $0.66 \pm 0.02$
& $4.42 \pm 0.16$
& $0.44 \pm 0.04$
\\

CCDDPM
& $3.23 \pm 0.10$
& $3.21 \pm 0.11$
& $7.72 \pm 0.24$
& $0.63 \pm 0.02$
& $2.98 \pm 0.12$
& $0.39 \pm 0.03$
\\

Scene-LDM
& $3.78 \pm 0.13$
& $3.64 \pm 0.14$
& $6.42 \pm 0.19$
& $0.71 \pm 0.01$
& $3.23 \pm 0.15$
& $0.27 \pm 0.02$
\\

Classical-LDM
& $2.76 \pm 0.09$
& $2.98 \pm 0.10$
& $5.62 \pm 0.17$
& $0.76 \pm 0.01$
& $3.44 \pm 0.14$
& $0.21 \pm 0.05$
\\

Q-LDM
& $1.98 \pm 0.07$
& $2.24 \pm 0.08$
& $3.22 \pm 0.12$
& $0.81 \pm 0.02$
& $2.72 \pm 0.10$
& $0.17 \pm 0.02$
\\

\textbf{Q-REM}
& $\best{0.54 \pm 0.03}$
& $\best{0.75 \pm 0.05}$
& $\best{1.21 \pm 0.07}$
& $\best{0.96 \pm 0.01}$
& $\best{1.02 \pm 0.06}$
& $\best{0.11 \pm 0.01}$
\\

\midrule
\multicolumn{7}{l}{\textbf{(b) UrbanRadio3D}} \\
\midrule

Log-distance
& $6.84 \pm 0.10$
& $7.62 \pm 0.14$
& $11.86 \pm 0.22$
& $0.49 \pm 0.02$
& $5.41 \pm 0.15$
& $0.58 \pm 0.03$
\\

RadioUNet
& $4.76 \pm 0.14$
& $5.64 \pm 0.18$
& $9.38 \pm 0.25$
& $0.62 \pm 0.02$
& $4.71 \pm 0.18$
& $0.47 \pm 0.03$
\\

CCDDPM
& $3.68 \pm 0.12$
& $3.91 \pm 0.14$
& $8.16 \pm 0.27$
& $0.60 \pm 0.02$
& $3.25 \pm 0.14$
& $0.41 \pm 0.03$
\\

Scene-LDM
& $4.02 \pm 0.15$
& $4.21 \pm 0.16$
& $6.95 \pm 0.21$
& $0.68 \pm 0.02$
& $3.49 \pm 0.17$
& $0.30 \pm 0.02$
\\

Classical-LDM
& $3.08 \pm 0.10$
& $3.37 \pm 0.12$
& $6.02 \pm 0.18$
& $0.73 \pm 0.01$
& $3.67 \pm 0.15$
& $0.24 \pm 0.02$
\\

Q-LDM
& $2.21 \pm 0.08$
& $2.63 \pm 0.09$
& $3.68 \pm 0.14$
& $0.79 \pm 0.01$
& $2.95 \pm 0.11$
& $0.16 \pm 0.01$
\\

\textbf{Q-REM}
& $\best{0.78 \pm 0.05}$
& $\best{0.96 \pm 0.06}$
& $\best{1.48 \pm 0.09}$
& $\best{0.93 \pm 0.01}$
& $\best{1.26 \pm 0.07}$
& $\best{0.09 \pm 0.01}$
\\

\bottomrule
\end{tabular*}

\caption{
Quantitative comparison on RadioMapSeer and UrbanRadio3D.
Results are mean$\pm$std over five seeds.
RMSE and radial MAE are in dB. Trend viol. denotes
the fraction of radial-bin pairs violating the propagation trend.
}
\label{tab:main_results}
\end{table*}

\subsection{Physics-Aware Objectives}
\label{subsec:physics_objectives}

All physical objectives are evaluated on $\widehat Y$ over valid
outdoor pixels. Building interiors, dilated building boundaries,
and visibility-incompatible regions are excluded whenever
required.

\subsubsection{Tx-Local Reconstruction}

Instead of forcing the Tx pixel to be the global maximum, we
preserve the local propagation pattern around the transmitter.
Let $M_{\mathrm{tx}}$ denote the valid mask within radius
$r_{\mathrm{tx}}$ of $\bm{u}$. The Tx-local loss is
\begin{equation}
\mathcal L_{\mathrm{tx}}
=
\frac{
\left\|
M_{\mathrm{tx}}
\odot
(\widehat Y-Y)
\right\|_1
}{
\|M_{\mathrm{tx}}\|_1+\varepsilon
}.
\label{eq:tx_loss}
\end{equation}

\subsubsection{Radial Propagation Consistency}

Let
$\{\mathcal A_k(\bm{u})\}_{k=1}^{K_r}$
be non-overlapping radial bins centered at the Tx, restricted to
valid LoS or free-space pixels. Denote the masked mean reception
strength in bin $k$ by
\begin{equation}
\widehat r_k
=
\frac{
\sum_{p\in\mathcal A_k(\bm{u})}
M_k(p)\widehat Y(p)
}{
\sum_{p\in\mathcal A_k(\bm{u})}
M_k(p)+\varepsilon
}.
\label{eq:radial_mean}
\end{equation}
Since reception strength should generally decrease with distance
in unobstructed regions, we impose
\begin{equation}
\mathcal L_{\mathrm{rad}}
=
\frac{1}{K_r-1}
\sum_{k=1}^{K_r-1}
\max
\left(
0,
\widehat r_{k+1}-\widehat r_k+m_r
\right),
\label{eq:radial_loss}
\end{equation}
where $m_r\geq0$ is a small margin. The constraint is applied only
to bin pairs containing sufficient valid pixels.

\subsubsection{Local Coordinate-Response Consistency}

For two nearby Tx coordinates $\bm{u}$ and $\bm{u}'$ from the
same scene, the model should reproduce the corresponding map
variation rather than forcing the two generated maps to be
identical. The paired samples use the same diffusion timestep and
Gaussian noise. Let $M_{\bm{u},\bm{u}'}$ denote their shared
valid-region mask. We define
\begin{equation}
\begin{aligned}
\mathcal L_{\mathrm{pair}}
={}&
\exp
\left(
-\frac{\|\bm{u}-\bm{u}'\|_2^2}{2\sigma_u^2}
\right)
\\
&\times
\frac{
\left\|
M_{\bm{u},\bm{u}'}
\odot
\left[
(\widehat Y_{\bm{u}}-\widehat Y_{\bm{u}'})
-
(Y_{\bm{u}}-Y_{\bm{u}'})
\right]
\right\|_1
}{
\|M_{\bm{u},\bm{u}'}\|_1+\varepsilon
}.
\end{aligned}
\label{eq:pairwise_loss}
\end{equation}
This objective preserves physically meaningful coordinate
sensitivity while allowing abrupt changes near visibility
transitions.

\subsubsection{Total Objective}

The final objective is
\begin{equation}
\mathcal L
=
\mathcal L_{\mathrm{diff}}
+
w_t
\left(
\lambda_{\mathrm{tx}}\mathcal L_{\mathrm{tx}}
+
\lambda_{\mathrm{rad}}\mathcal L_{\mathrm{rad}}
+
\lambda_{\mathrm{pair}}\mathcal L_{\mathrm{pair}}
\right),
\label{eq:total_loss}
\end{equation}
where $w_t$ is a diffusion-SNR-dependent weight that suppresses
physical losses at highly corrupted timesteps. The physical-loss
weights are also linearly warmed up during fine-tuning.

\paragraph{Training and inference.}
Q-REM is trained in three stages. We first pretrain and freeze the residual autoencoder, then train the conditional latent diffusion model using $\mathcal{L}_{\mathrm{diff}}$, and finally fine-tune it
using Eq.~\eqref{eq:total_loss}. At inference, DDIM samples a residual latent conditioned on the scene and Tx coordinate. The decoded residual is added to the analytical prior to obtain the final REM.

\newcommand{\second}[1]{\underline{#1}}

\section{Experiments}
\label{sec:experiments}
\begin{table}[tb]
\centering

\small
\setlength{\tabcolsep}{2pt}
\renewcommand{\arraystretch}{1.08}

\begin{tabular}{@{}lcccc@{}}
\toprule
Model
&
Analytic
&
128-shot
&
512-shot
&
$p=0.01$
\\
\midrule

Q-LDM
&
$2.01{\pm}0.03$
&
$2.67{\pm}0.02$
&
$2.54{\pm}0.02$
&
$2.13{\pm}0.02$
\\

Q-REM
&
$\mathbf{1.25{\pm}0.02}$
&
$\mathbf{1.68{\pm}0.01}$
&
$\mathbf{1.52{\pm}0.02}$
&
$\mathbf{1.29{\pm}0.01}$
\\

\bottomrule
\end{tabular}

\caption{
Finite-shot and quantum-noise robustness
on the fixed unseen-city subset (RMSE in dB).
}
\label{tab:quantum_robustness}

\end{table}
\begin{figure*}[tb]
    \centering
    \includegraphics[width=\textwidth]
    {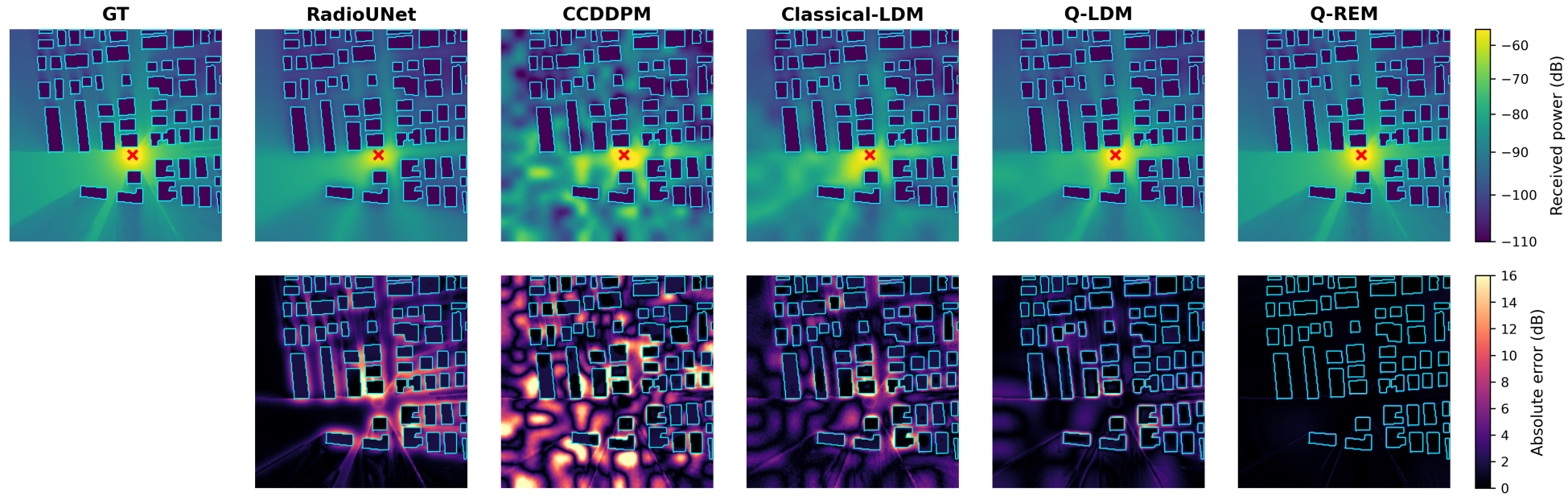}
    \caption{
    Qualitative comparison on the RadioMapSeer
    unseen-Tx-coordinate test set.
    }
    \label{fig:qualitative_rms}
\end{figure*}

\begin{figure*}[tb]
    \centering
    \includegraphics[width=\textwidth]
    {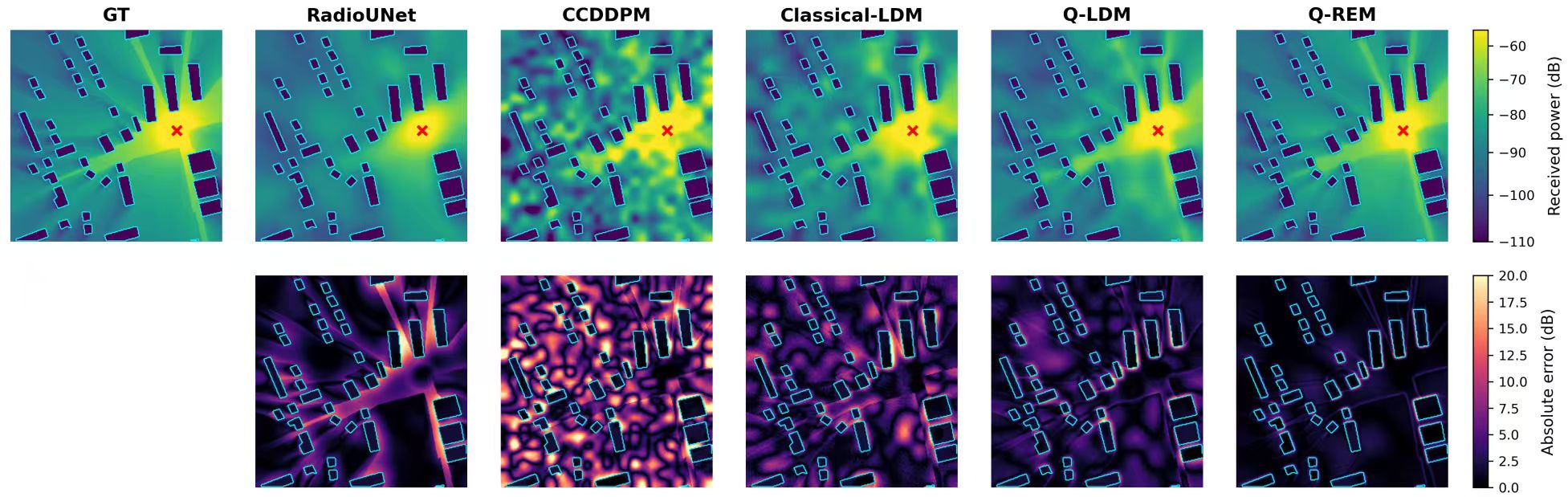}
    \caption{
    Qualitative comparison on the UrbanRadio3D
    unseen-city test set.
    }
    \label{fig:qualitative_urban3d}
\end{figure*}

\begin{figure*}[tb]
\centering
\begin{minipage}[t]{0.49\textwidth}
    \centering

    \begin{minipage}[t]{0.48\linewidth}
        \centering
        \includegraphics[width=\linewidth]
        {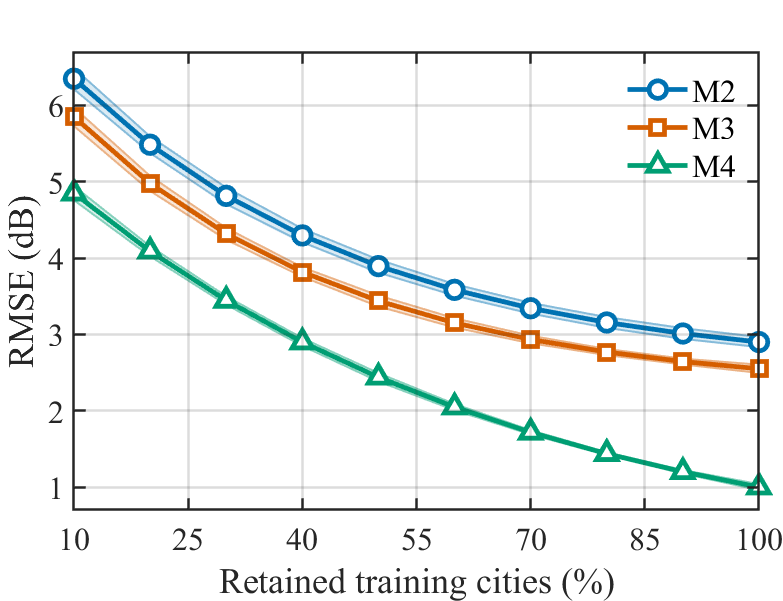}

        {\small (a) Low-data generalization}
    \end{minipage}
    \hfill
    \begin{minipage}[t]{0.48\linewidth}
        \centering
        \includegraphics[width=\linewidth]
        {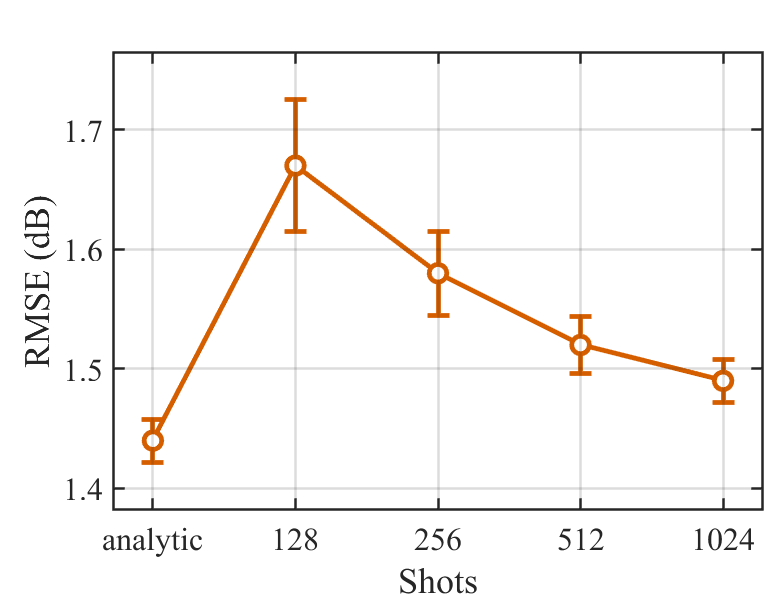}

        {\small (b) Finite-shot robustness}
    \end{minipage}

    \caption{
    Quantum analysis: (a) low-data generalization and (b) finite-shot robustness.
    }
    \label{fig:quantum_analysis}
\end{minipage}\hfill
\begin{minipage}[t]{0.49\textwidth}
    \centering

    \begin{minipage}[t]{0.48\linewidth}
        \centering
        \includegraphics[width=\linewidth]
        {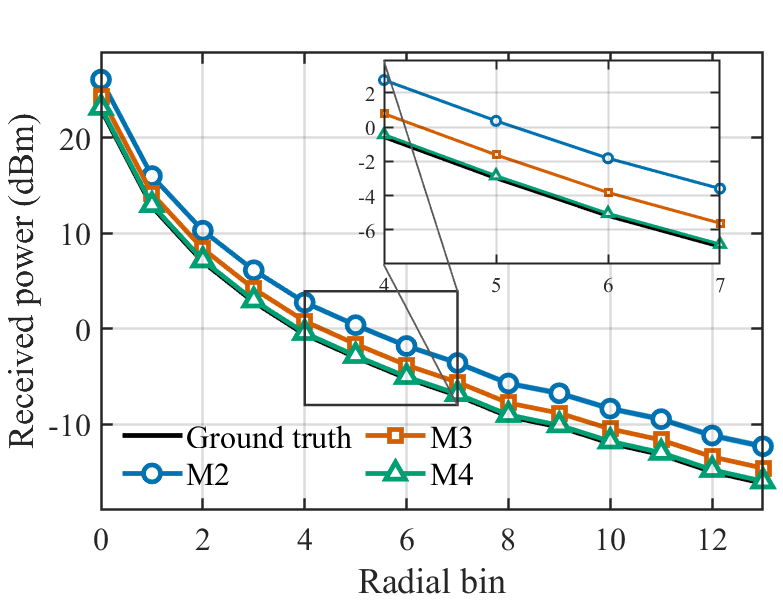}

        {\small (a) Radial propagation profiles}
    \end{minipage}
    \hfill
    \begin{minipage}[t]{0.48\linewidth}
        \centering
        \includegraphics[width=\linewidth]
        {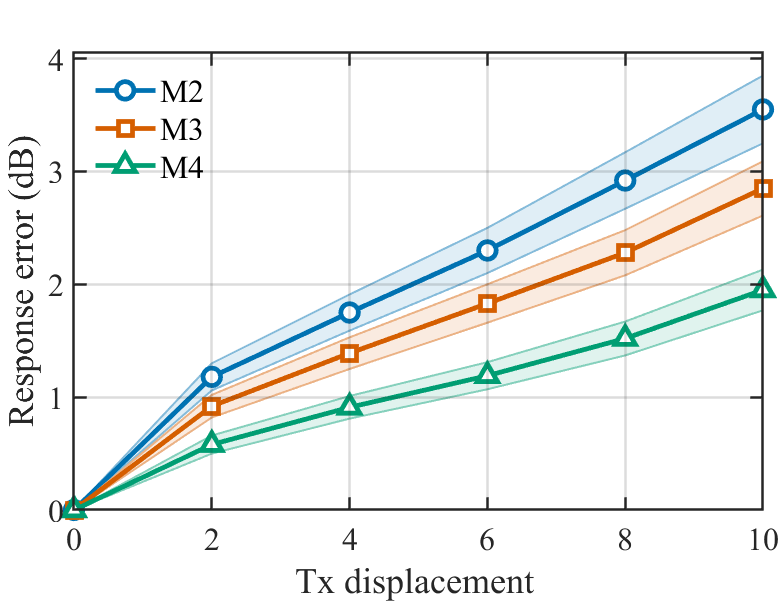}

        {\small (b) Coordinate-continuity error}
    \end{minipage}

    \caption{
    Physics-consistency analysis: (a) radial
propagation profiles and (b) coordinate-response error.
    }
    \label{fig:physics_analysis}
\end{minipage}
\end{figure*}

\begin{table*}[tb]
\centering

\small
\setlength{\tabcolsep}{4pt}
\renewcommand{\arraystretch}{1.08}

\begin{tabular*}{\textwidth}{@{\extracolsep{\fill}}lccccc@{}}
\toprule
Variant
&
RMSE $\downarrow$
&
SSIM $\uparrow$
&
\begin{tabular}[c]{@{}c@{}}
Radial\\
MAE $\downarrow$
\end{tabular}
&
\begin{tabular}[c]{@{}c@{}}
Trend\\
Violation $\downarrow$
\end{tabular}
&
\begin{tabular}[c]{@{}c@{}}
Coordinate\\
Error $\downarrow$
\end{tabular}
\\
\midrule

M1: Scene-LDM
&
$6.51{\pm}0.04$
&
$0.694{\pm}0.04$
&
$1.37{\pm}0.27$
&
$0.164{\pm}0.06$
&
$5.24{\pm}1.28$
\\

M2: Matched Classical
&
$5.68{\pm}0.06$
&
$0.727{\pm}0.04$
&
$1.33{\pm}0.21$
&
$0.176{\pm}0.08$
&
$3.04{\pm}0.98$
\\

M3: PQC
&
$5.63{\pm}0.01$
&
$0.772{\pm}0.02$
&
$1.27{\pm}0.22$
&
$0.158{\pm}0.04$
&
$2.78{\pm}0.87$
\\

M3 w/o Entanglement
&
$5.12{\pm}0.05$
&
$0.845{\pm}0.02$
&
$1.50{\pm}0.17$
&
$0.162{\pm}0.05$
&
$2.56{\pm}0.82$
\\

M3 Frozen Random PQC
&
$3.22{\pm}0.08$
&
$0.839{\pm}0.03$
&
$1.46{\pm}0.19$
&
$0.166{\pm}0.04$
&
$2.24{\pm}0.68$
\\

M4 w/o Radial Loss
&
$2.78{\pm}0.05$
&
$0.880{\pm}0.01$
&
$1.41{\pm}0.14$
&
$0.165{\pm}0.03$
&
$1.43{\pm}0.32$
\\

M4 w/o Continuity Loss
&
$2.12{\pm}0.03$
&
$0.892{\pm}0.02$
&
$1.36{\pm}0.11$
&
$0.165{\pm}0.03$
&
$1.32{\pm}0.22$
\\

M4: Full Q-REM
&
$\mathbf{1.31{\pm}0.02}$
&
$\mathbf{0.925{\pm}0.01}$
&
$\mathbf{1.22{\pm}0.11}$
&
$\mathbf{0.148{\pm}0.02}$
&
$\mathbf{1.12{\pm}0.17}$
\\

\bottomrule
\end{tabular*}

\caption{
Component ablation and quantum--classical comparison
on the fixed unseen-city subset under identical evaluation
settings and five seeds.
}
\label{tab:component_ablation}

\end{table*}

\subsection{Experimental Settings}
\label{subsec:experimental_settings}

\paragraph{Datasets and protocols.}
We evaluate Q-REM on RadioMapSeer and UrbanRadio3D.
RadioMapSeer is obtained from the IEEE DataPort collection
\emph{Dataset of Pathloss and ToA Radio Maps With Localization
Application}~\cite{yapar2022dataset}. Our processed subset
contains 900 training/validation REMs and 80 independent test
REMs, each associated with its original urban scene, Tx
coordinate, building geometry, and valid receiver mask.
UrbanRadio3D, released with RadioDiff-3D, provides path-loss maps,
three-dimensional building distributions, building heights, and
base-station coordinates~\cite{wang2025radiodiff3d_dataset}. 

We consider three leakage-controlled protocols:
\emph{unseen-Tx-coordinate}, where test Tx coordinates are
excluded while their scenes remain available;
\emph{spatial-block extrapolation}, where a contiguous Tx region
is held out; and \emph{unseen-city}, where complete test cities
are excluded from training and validation.
For unseen-city evaluation, all REMs from the same city remain in the same partition.
Normalization statistics and analytical-prior parameters are
estimated using the training split only, and all metrics are
reported after inverse normalization.

\paragraph{Baselines and metrics.}
We compare Q-REM with the analytical log-distance prior,
RadioUNet on both datasets, the
pixel-space CCDDPM, Scene-LDM, Classical-LDM, and Q-LDM.
Classical-LDM and Q-LDM use the same inputs, conditioning
dimension, U-Net modulation locations, and nearly identical
conditioning budgets, with a parameter-count difference of
$1.9\%$ relative to Classical-LDM.

Map fidelity is evaluated using RMSE, MAE, SSIM, and
Wasserstein-1 distance.
Physical consistency is evaluated using radial MAE,
propagation-trend disagreement, and coordinate-continuity error.
Table~\ref{tab:main_results} reports the principal RMSE, SSIM,
and propagation-consistency results.

\paragraph{Implementation details.}
The residual autoencoder is pretrained with reconstruction,
gradient, and SSIM objectives and is then frozen.
The latent diffusion model is first trained using noise prediction
and subsequently fine-tuned with the physics-aware objectives.
All latent-diffusion variants use 100-step DDIM sampling.

The default PQC contains four qubits and two data-reuploading
layers and is trained using analytic expectation values from a
differentiable state-vector simulator.
Finite-shot evaluation uses 128, 256, 512, and 1024 shots, and
quantum-noise evaluation uses depolarizing probabilities
$p\in\{0.001,0.005,0.01\}$.
All principal models are trained with five random seeds, and
results are reported as mean $\pm$ standard deviation.

Table~\ref{tab:main_results} uses the complete evaluation splits.
Tables~\ref{tab:component_ablation} and~\ref{tab:quantum_robustness}
use fixed diagnostic subsets shared by all variants within each
table; therefore, their absolute RMSE values are intended for
within-table comparison.

\subsection{Main Results}
\label{subsec:main_results}
\paragraph{Overall comparison.}
As shown in Table~\ref{tab:main_results}, Q-REM achieves the
lowest RMSE across all six dataset--protocol combinations and the
highest unseen-city SSIM on both benchmarks. Relative to Q-LDM,
the strongest non-physics-aware latent baseline, Q-REM reduces
RMSE by $59.8\%$--$72.7\%$ across the evaluated settings.
The unseen-city protocol remains the most challenging, confirming
the difficulty of generalizing to previously unobserved urban
layouts.

\paragraph{Quantum and physics-aware improvements.}
Under unseen-city evaluation, PQC conditioning reduces RMSE by
$42.7\%$ and $38.9\%$ relative to the parameter-matched classical
conditioner on RadioMapSeer and UrbanRadio3D, respectively.
Physics-aware learning further reduces RMSE by $62.4\%$ and
$59.8\%$ relative to Q-LDM. It also decreases radial MAE by
$62.5\%$ and $57.3\%$, and trend violation by $35.3\%$ and
$43.8\%$, respectively. These results demonstrate complementary
improvements in reconstruction accuracy and propagation consistency.

\subsection{Qualitative Results}
\label{subsec:qualitative_results}

\paragraph{RadioMapSeer comparison.}
Figure~\ref{fig:qualitative_rms} shows that RadioUNet captures
the coarse coverage pattern but produces substantial errors near
shadowed regions and building boundaries.
CCDDPM and Classical-LDM recover more local structure, although
obstacle-related artifacts remain.
Q-LDM provides a closer approximation, while Q-REM produces the
smallest and most spatially localized errors.

\paragraph{UrbanRadio3D comparison.}
Figure~\ref{fig:qualitative_urban3d} presents a more challenging
unseen-city case with three-dimensional building geometry.
The deterministic and pixel-diffusion baselines recover the broad
coverage region but blur several obstacle-induced transitions.
Q-REM better preserves both the high-reception region around the
Tx and the shadowed regions behind buildings.

\subsection{Quantum and Physics Analysis}
\label{subsec:quantum_physics_analysis}

\paragraph{Low-data and finite-shot behavior.}
Figure~\ref{fig:quantum_analysis}(a) shows that Q-LDM
consistently outperforms the matched Classical-LDM across all
training-data fractions, with a more visible advantage when only
$10\%$ or $25\%$ of the training cities are retained.
Q-REM achieves the lowest RMSE throughout the low-data regime. As shown in Fig.~\ref{fig:quantum_analysis}(b), finite-shot
evaluation introduces the largest degradation at 128 shots,
whereas increasing the shot number progressively approaches the
analytic-expectation result.
This illustrates the sensitivity to approximate expectation estimation.

\paragraph{Propagation and coordinate consistency.}
Figure~\ref{fig:physics_analysis}(a) shows that Q-REM follows the
ground-truth radial profile more closely than Classical-LDM and
Q-LDM, particularly at medium and long distances.
Figure~\ref{fig:physics_analysis}(b) further shows that Q-REM
maintains the lowest response error as the Tx displacement
increases.
The physical objectives therefore reduce radial propagation bias
while improving local coordinate sensitivity.

\subsection{Ablation and Robustness Analysis}
\label{subsec:ablation_efficiency}

\paragraph{Quantum-conditioning ablations.} Table~\ref{tab:component_ablation} shows that the PQC conditioner improves RMSE and SSIM over the parameter-matched classical conditioner on this subset. The frozen random PQC and the variant without entanglement both obtain lower RMSE than the trained entangling PQC. Thus, these ablations do not establish that circuit training or entanglement alone is necessary for the observed gains.
In contrast, removing either physics-aware objective degrades the corresponding propagation-consistency metric. The full Q-REM has the best reported values across these metrics.

\paragraph{Finite-shot and noise robustness.}
Table~\ref{tab:quantum_robustness} evaluates the quantum-conditioned
models under approximate expectation estimation and depolarizing
noise. The largest finite-shot degradation occurs at 128 shots. Q-REM has lower RMSE than Q-LDM in every reported setting. These simulations do not establish quantum speedup or hardware performance.

\section{Conclusion}

In this paper, we proposed Q-REM, a quantum-conditioned
physics-aware latent diffusion framework for continuous and multi-scene radio-map generation. Q-REM combines continuous scene--coordinate conditioning, a compact PQC conditioner, and physics-residual latent diffusion for multi-scene REM generation. Experiments on RadioMapSeer and UrbanRadio3D show improvements in reconstruction and propagation consistency under all three evaluation protocols. Parameter-matched and finite-shot comparisons support the utility of quantum conditioning.

\clearpage
\section*{Acknowledgments}
This work is supported by Department of Science and Technology of Guangdong Province (No. 2025QN12X143).

\bibliography{references}
\end{document}